\documentclass[%
 reprint,
  superscriptaddress,
 amsmath,amssymb,amsfonts,
 aps,
 prl,
 floatfix,
 longbibliography
]{revtex4-2}
\usepackage{comment}
\usepackage[utf8]{inputenc}
\usepackage[pdftex]{graphicx} \graphicspath{{}}
\usepackage{float} \usepackage{color}
\usepackage[pdftex,colorlinks=true]{hyperref}
\usepackage{subfigure}
\hypersetup{
  colorlinks=true,
  linkcolor=blue,
  citecolor = blue,
  urlcolor=blue,
}

\usepackage{mathtools}

\DeclarePairedDelimiterX\braket[2]{\langle}{\rangle}{#1 \delimsize\vert #2}
\DeclarePairedDelimiterX\expval[3]{\langle}{\rangle}{#1 \delimsize\vert #2  \delimsize\vert #3}
\DeclarePairedDelimiterX\proj[2]{\delimsize\vert#1\rangle}{\langle#2\delimsize\vert}{ }
\usepackage{siunitx}

\usepackage{tikz}
\usetikzlibrary{arrows, arrows.meta}
\usepackage[T1]{fontenc}

\usepackage{tikz}
\definecolor{lime}{HTML}{A6CE39}

\begin{document}
\title{Frustration-induced liquefaction in dipolar lattice gases}
\author{Rukmani Bai}
\email{rukmani@iiit.ac.in}
\affiliation{Centre for Quantum Science and Technology, International Institute of Information Technology Hyderabad, Gachibowli,
Hyderabad, Telangana 500032, India}

\author{Arjo Dasgupta}

\email{arjo.dasgupta@itp.uni-hannover.de}
\affiliation{Institut f\"ur Theoretische Physik, Leibniz Universit\"at Hannover,
Appelstrasse 2, D-30167 Hannover, Germany}
\author{Luis Santos}
\email{santos@itp.uni-hannover.de}
\affiliation{Institut f\"ur Theoretische Physik, Leibniz Universit\"at Hannover,
Appelstrasse 2, D-30167 Hannover, Germany}

\begin{abstract}
Kinetic frustration can bind a quantum liquid without strengthening the
attraction between its particles. We show that hard-core dipolar bosons on
a triangular ladder form a self-bound liquid at arbitrarily weak
attraction at the Lifshitz point, where the band minimum becomes quartic
before splitting into two. The onset of binding is consistent with a
continuous transition on the single-minimum side but exhibits a finite
density jump on the two-minimum side. At stronger attraction, the
liquid--solid transition doubles the droplet density from half to full
filling. Frustration also stabilizes a chiral liquid on the ladder and
a spiral liquid, with a spatially winding superfluid phase, on the
two-dimensional triangular lattice. In two dimensions, frustration
lowers the binding threshold without widening the liquid regime. These
results identify band flattening as a route to self-bound Luttinger liquids
with weak dipoles.
\end{abstract}

\maketitle

Competing exchange interactions can favor spiral order or lead to
magnetization jumps near saturation in quantum
magnets~\cite{Arlego2011,BalentsStarykh2016}. In itinerant systems,
frustration can come from hopping itself, as demonstrated in triangular
moir\'e materials and optical-lattice Fermi--Hubbard
simulators~\cite{Ciorciaro2023,Lebrat2024}. Frustrated motion can also
promote binding: hole--magnon composites were predicted in doped zigzag
ladders~\cite{MoreraKinetic2024} and observed in a Rydberg-array simulator
of the bosonic $t$--$J$ model~\cite{Qiao2025}. Can changing how particles
move, without strengthening their attraction, turn a gas into a
self-bound liquid?

Dipolar gases provide a platform for testing this idea. Experiments with
erbium have realized extended Bose--Hubbard models and imaged density waves in a regime where intersite interactions dominate
tunneling~\cite{Baier2016,Su2023}. 
Polar molecules also offer tunable 
couplings~\cite{Carroll2025}, while Rydberg dressing has
enabled extended Bose--Hubbard simulation with repulsive nonlocal
interactions~\cite{Weckesser2025}. Separate experiments on ultracold gases have demonstrated
two controls relevant for this paper: lattice driving can frustrate hopping on
triangular plaquettes~\cite{Struck2011}, and rotating magnetic fields or
microwave dressing can reverse the sign of the dipolar interaction
in atomic or molecular gases, respectively~\cite{Tang2018,Yuan2026}.

A self-bound liquid has a finite equilibrium density at zero pressure.
In a dipolar lattice, compressible droplets with mobile
vacancies~\cite{Li2020} are distinct from self-bound Mott states with one
particle per site. At finite on-site repulsion, superexchange can stabilize
the liquid~\cite{Morera2023}. Even in the hard-core limit, changing the
dipolar interaction through transverse confinement can broaden the liquid
regime~\cite{Korbmacher2023}. Other routes to lattice droplets include Bose
mixtures and cavity-mediated attraction~\cite{Morera2020,KarpovPiazza2022}.
Here we instead tune the hopping while keeping the dipolar interaction
profile fixed.



\begin{figure}[t]
    \centering
    \includegraphics[width=0.85\linewidth]{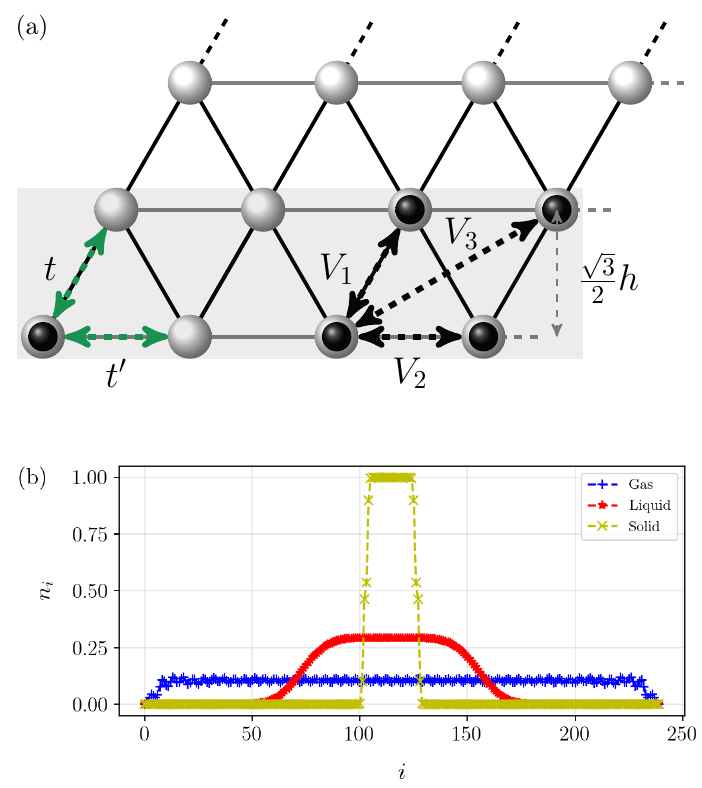} 
    \caption{(a) Triangular lattice with the ladder highlighted. (b) Representative site-resolved density profiles $n_i$ on the ladder in the unbound gas, self-bound liquid, and self-bound solid phases.}
    \label{fig:1}
\end{figure}




\begin{figure*}[t!]
\includegraphics[width=\textwidth]{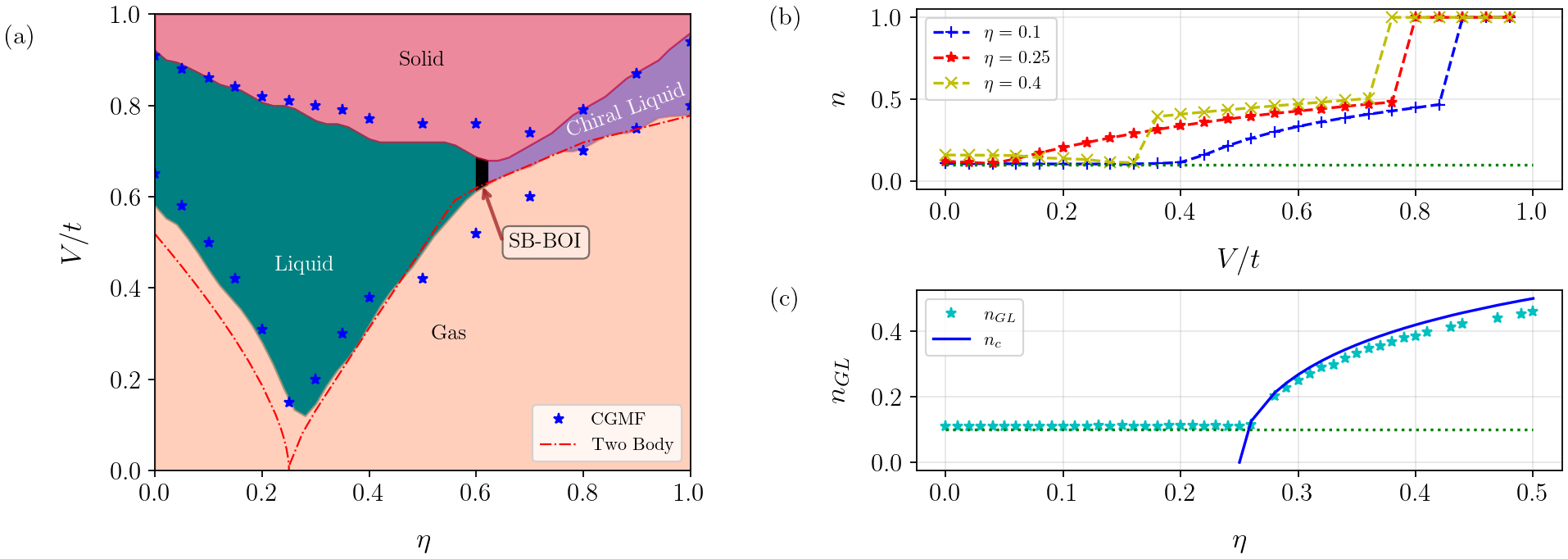}
\caption{(a) Phase diagram of the equilateral ladder ($h=1$) for
$N=24$ particles on $L=240$ sites. Shaded regions show the phases
identified by density-matrix renormalization group (DMRG) calculations
with TeNPy~\cite{Hauschild2018} with a maximum bond dimension
$\chi_{\max}=600$. Red dash-dotted lines mark the two-body binding
threshold; blue stars mark the phase boundaries from cluster
Gutzwiller mean-field (CGMF) calculations. (b) Bulk filling $n$ versus
$V/t$ for $\eta=0.1,\,0.25,\,0.4$. (c) Droplet filling at the
gas--liquid transition, $n_{\rm GL}$, from DMRG (stars), compared with
the Fermi-sea estimate $n_c$ (line). The green dotted lines in (b) and
(c) mark the mean filling $N/L=0.1$, below which these simulations
cannot resolve a droplet.}
\label{fig:2}
\end{figure*}


In this Letter, we study hard-core dipolar bosons on a triangular ladder,
where competition between hoppings flattens the band minimum before
splitting it into two. At the ladder Lifshitz point, the two-body binding
threshold vanishes, and the many-body results are consistent with
liquefaction at arbitrarily weak attraction. The two-body threshold
closely tracks the boundary between an unbound gas, in which the particles spread
across the ladder, and a liquid, in which they form a compressible
droplet at fractional filling. Many-body calculations are consistent
with a droplet density that grows continuously from zero on the
single-minimum side and resolve a finite density jump on the
two-minimum side. At stronger attraction, the liquid undergoes a
first-order transition to a self-bound Mott insulator (the solid),
doubling the droplet's bulk filling from $n=1/2$ to $n=1$.
Frustration also changes the order within the droplet, stabilizing a
chiral liquid on the ladder and a spiral liquid on the two-dimensional
triangular lattice. In two dimensions, frustration lowers the
self-binding threshold without widening the liquid regime. The
low threshold on the ladder suggests a route to self-bound
superfluids with weak magnetic dipoles: flatten the band minimum
without suppressing the bare hopping.

\paragraph*{Model.--}
\label{sec2}
We consider hard-core dipolar bosons on a triangular optical ladder in
the $xy$ plane [Fig.~\ref{fig:1}(a)]. The legs run along $x$ and are
separated by $\sqrt{3}h/2$ in units of the lattice spacing along a leg;
$h=1$ gives equilateral plaquettes. Odd and even site indices label the
lower and upper legs, respectively. The nearest-neighbor hopping is
$t>0$, and the next-nearest-neighbor hopping is $t'=-\eta t$, with
$\eta\geq0$. A periodic lattice drive can make $t'$ negative~\cite{Lignier2007, Struck2011}.

We take the effective dipolar interaction to have the opposite sign to
that of dipoles statically polarized along $z$: it is attractive in the
$xy$ plane and repulsive along $z$. This antidipolar interaction can be
engineered by rapidly rotating the magnetic field for magnetic
atoms~\cite{Giovanazzi2002,Tang2018} or by microwave dressing for polar
molecules~\cite{Karman2025, Yuan2026}.

The system is described by the extended Bose--Hubbard Hamiltonian
\begin{equation}
\begin{split}
\hat H ={}& -t\sum_i
\bigl(\hat b_i^\dagger \hat b_{i+1}
-\eta\hat b_i^\dagger \hat b_{i+2}+\text{H.c.}\bigr)\\
&-\sum_i\sum_{r>0} V_r\hat n_i\hat n_{i+r},
\end{split}
\label{eq:H_trlad}
\end{equation}
where $\hat b_i$ annihilates a hard-core boson, $\hat n_i=\hat b_i^\dagger\hat b_i$,
and the interaction strengths are
\begin{equation}
V_r =
\begin{cases}
8V/(r^2+3h^2)^{3/2}, & r \text{ odd},\\
8V/r^3, & r \text{ even},
\end{cases}
\end{equation}
with $V>0$. At $h=0$, the ladder reduces to a linear chain with
$V_1=8V_2$; at $h=1$, $V_1=V_2=V$.

\paragraph*{Self-binding.--}
First consider the linear chain with nearest-neighbor hopping
($\eta=h=0$). At weak attraction and without external confinement, the
particles spread across the lattice, forming a gas whose density vanishes
as the system size increases at fixed particle number. Strong attraction
instead binds the particles into a domain of singly occupied sites, a
self-bound Mott insulator that we call the solid. In the narrow interval
between the gas and solid, mobile vacancies are confined within a
self-bound droplet with bulk filling $0<n<1$. Its interior is a Luttinger
liquid, so we refer to this phase as the liquid~\cite{Morera2023}.
Figure~\ref{fig:1}(b) illustrates the three density profiles on the
ladder.

The hopping in Eq.~\eqref{eq:H_trlad} gives the single-particle dispersion
$\varepsilon(q)=-2t(\cos q-\eta\cos 2q)$. It has one minimum at $q=0$
for $\eta<1/4$ and two at $q=\pm Q$ for $\eta>1/4$, where
$Q=\arccos[1/(4\eta)]$. At the Lifshitz point, $\eta=1/4$, the curvature
at $q=0$ vanishes and the leading dispersion is quartic. This flattening
reduces the kinetic cost of forming a droplet. As we show below, it
widens the liquid regime rather than extending the solid to weak
attraction.



\begin{figure}[t!]
\includegraphics[width=0.95\columnwidth]{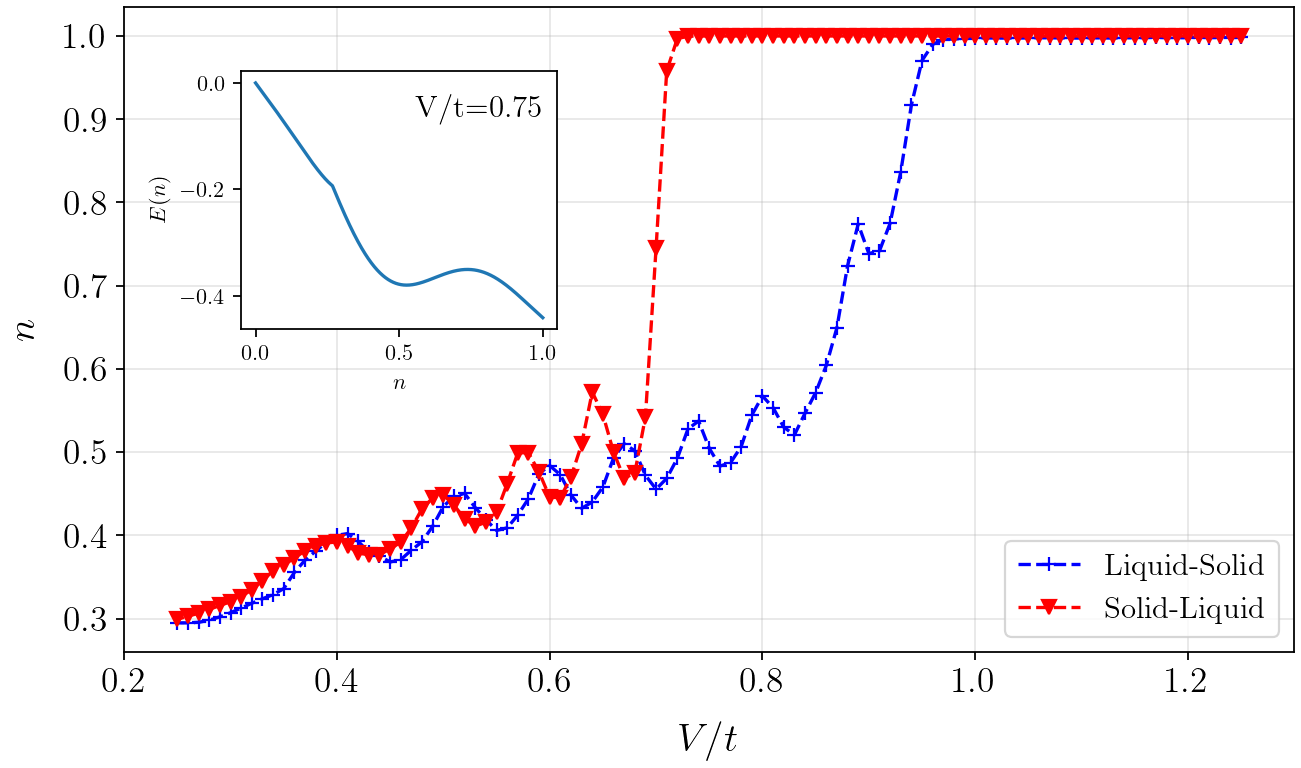}
\caption{Hysteresis in the droplet filling $n$ as $V/t$ is swept across
the liquid--solid transition at $\eta=0.3$. The upward sweep (blue
crosses) starts from the ground state at $V/t=0.25$; the downward sweep
(red triangles) starts from the ground state at $V/t=1.25$. Both use
the time-dependent variational principle in TeNPy~\cite{Hauschild2018}.
Inset: Jordan--Wigner variational energy versus $n$ at
$V/t=0.75$~\cite{SM}, within the hysteresis loop. The solid ($n=1$) has
the lower energy, while the liquid ($n\simeq0.5$) remains a local minimum.}
\label{fig:4}
\end{figure}




\begin{figure*}[t!]
\includegraphics[width=0.95\textwidth]{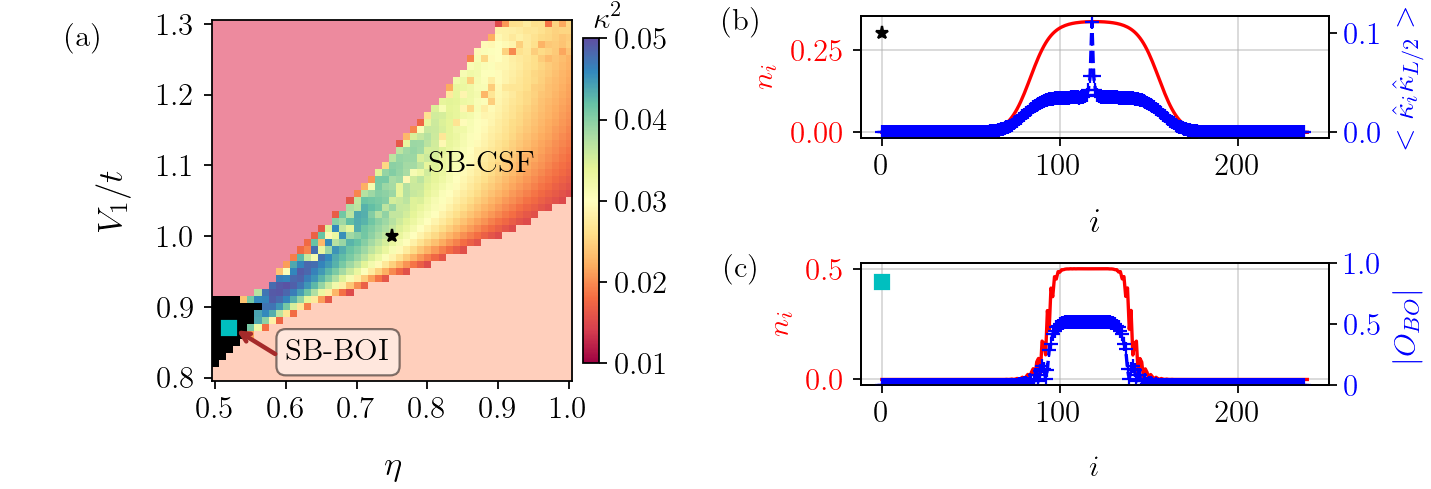}
\caption{(a) DMRG phase diagram for $\eta>1/2$ on a ladder with
$V_2=V_1/2$, $N=24$ particles on $L=240$ sites, and maximum bond
dimension $\chi_{\max}=600$. In the self-bound chiral liquid, the
color scale shows the chirality correlations $\kappa^2 \equiv \lim_{r\gg 1} \langle \hat\kappa_{L/2}\hat\kappa_{L/2+r}\rangle$ within the
central density plateau. Black, salmon, and pink regions mark the self-bound bond-order insulator (SB-BOI), the unbound chiral superfluid gas, and the solid, respectively. (b) Site density $n_i$ and chirality correlation with
the central site, $\langle\hat\kappa_i\hat\kappa_{L/2}\rangle$, in a
chiral droplet at $\eta=0.75$ and $V_1/t=1.0$. (c) Site density $n_i$
and bond-order magnitude $|O_{\rm BO}|$ in a bond-ordered droplet at
$\eta=0.52$ and $V_1/t=0.87$.}
\label{fig:3}
\end{figure*}


\paragraph*{Gas--liquid transition.--}
Figure~\ref{fig:2}(a) shows the phase diagram of the equilateral ladder
as a function of $\eta$ and $V/t$. As $\eta$ approaches the Lifshitz point
from either side, the two-body binding threshold falls to zero. The
many-body phase diagram is consistent with a liquid wedge that reaches
$V/t=0$ at $\eta=1/4$.

The two-body binding threshold closely tracks the gas--liquid boundary.
For $\eta<1/4$, we find this threshold by following the lowest two-body
level at total momentum $K=0$ to the continuum edge
$2\varepsilon (q=0)$~\cite{Valiente2008,SM}. The finite mean filling
$0.1$ limits the resolution of dilute droplets and can account for the
small offset from the DMRG boundary. The DMRG results are consistent
with a continuous onset, with vanishing droplet density and binding
energy at the transition. Within the liquid, the bulk filling increases
continuously toward $1/2$ as the attraction grows.

For $\eta>1/4$, the two-body threshold still tracks the gas--liquid boundary~\cite{SM},
but DMRG resolves a finite jump in the droplet density. The jump signals
a first-order onset of self-binding, akin to a magnetization jump at
saturation~\cite{Aligia2000,Arlego2011}. The two-body calculation does
not fix the jump, but it identifies the leading pairing
channel~\cite{SM}. Just above the Lifshitz point, the first pair binds
particles from opposite minima. Beyond $\eta\simeq0.56$, both particles
come from the same minimum. The change of channel is accompanied by a
kink in the boundary, also seen in DMRG. The preference for
same-minimum pairing is consistent with the chiral liquid found below.

To estimate the jump, we evaluate the full Jordan--Wigner fermion
Hamiltonian in a free Fermi sea of the bare band~\cite{SM}. For $1/4<\eta<1/2$, the
estimated onset density $n_c=\pi^{-1}\arccos[1/(2\eta)-1]$ is where
the two occupied momentum intervals merge at $q=0$. This estimate agrees
reasonably well with the DMRG density jump [Fig.~\ref{fig:2}(c)]. The merger also offers
a qualitative interpretation of the single peak at $q=0$ in the
bosonic momentum distribution obtained by DMRG.

\paragraph*{Liquid--solid transition.--}
At stronger attraction, the liquid undergoes a first-order transition
to the solid. The liquid--solid transition is characterized for any $\eta$ by a jump of the 
bulk filling from $n=1/2$ to $n=1$. Therefore, the droplet length halves at
fixed particle number, up to edge corrections. The Jordan--Wigner
ansatz reproduces this jump. At coexistence, the bulk energy density
relative to the line joining the vacuum and the unit-filled solid is
invariant under particle--hole exchange, $n\to1-n$. This symmetry
requires a unique homogeneous liquid minimum, if present, to lie at
half filling (for more details see \cite{SM}). The ansatz also predicts a range of $V/t$ in which both
phases are locally stable, see the inset of Fig.~\ref{fig:4}. Consistent with this bistability, slow
interaction sweeps into and out of the solid regime yield a hysteresis
loop in the droplet density, as we observe using time-dependent
variational principle calculations~[Fig.~\ref{fig:4}].

\paragraph*{Chiral and bond-ordered droplets.--}
For $\eta\gtrsim0.6$, DMRG finds a self-bound chiral liquid, consistent
with the preference for same-minimum pairing. We identify the liquid by
nonzero chirality correlations $\langle\hat\kappa_i\hat\kappa_j\rangle$
within the density plateau [Fig.~\ref{fig:3}(b)], with
$\hat\kappa_j=\frac{i}{2}
(\hat b^\dagger_{j+1}\hat b_j-\hat b^\dagger_j\hat b_{j+1})$%
~\cite{Greschner2013,Dasgupta2026}. The chiral liquid region broadens with
increasing $\eta$ [Fig.~\ref{fig:3}(a)].

Near $\eta=0.5$, we also find a self-bound bond-order insulator at
$n=1/2$, with an alternating bond-order parameter
$O_{\rm BO}\coloneqq\langle\hat b^\dagger_i\hat b_{i+1}
-\hat b^\dagger_{i+1}\hat b_{i+2}\rangle\simeq\pm 0.5$
[Fig.~\ref{fig:3}(c)]. The order is analogous to that of the
Majumdar--Ghosh model~\cite{Majumdar1970}, but here the half-filled
plateau forms by self-binding. The bond-ordered region is narrow at
$V_2=V_1$ [Fig.~\ref{fig:2}(a)] and broadens at $V_2=V_1/2$
[Fig.~\ref{fig:3}(a)], a ratio that can be reached by changing the
spacing between the ladder legs.



\begin{figure}[t!]
    \centering
    \includegraphics[width=1.0\linewidth]{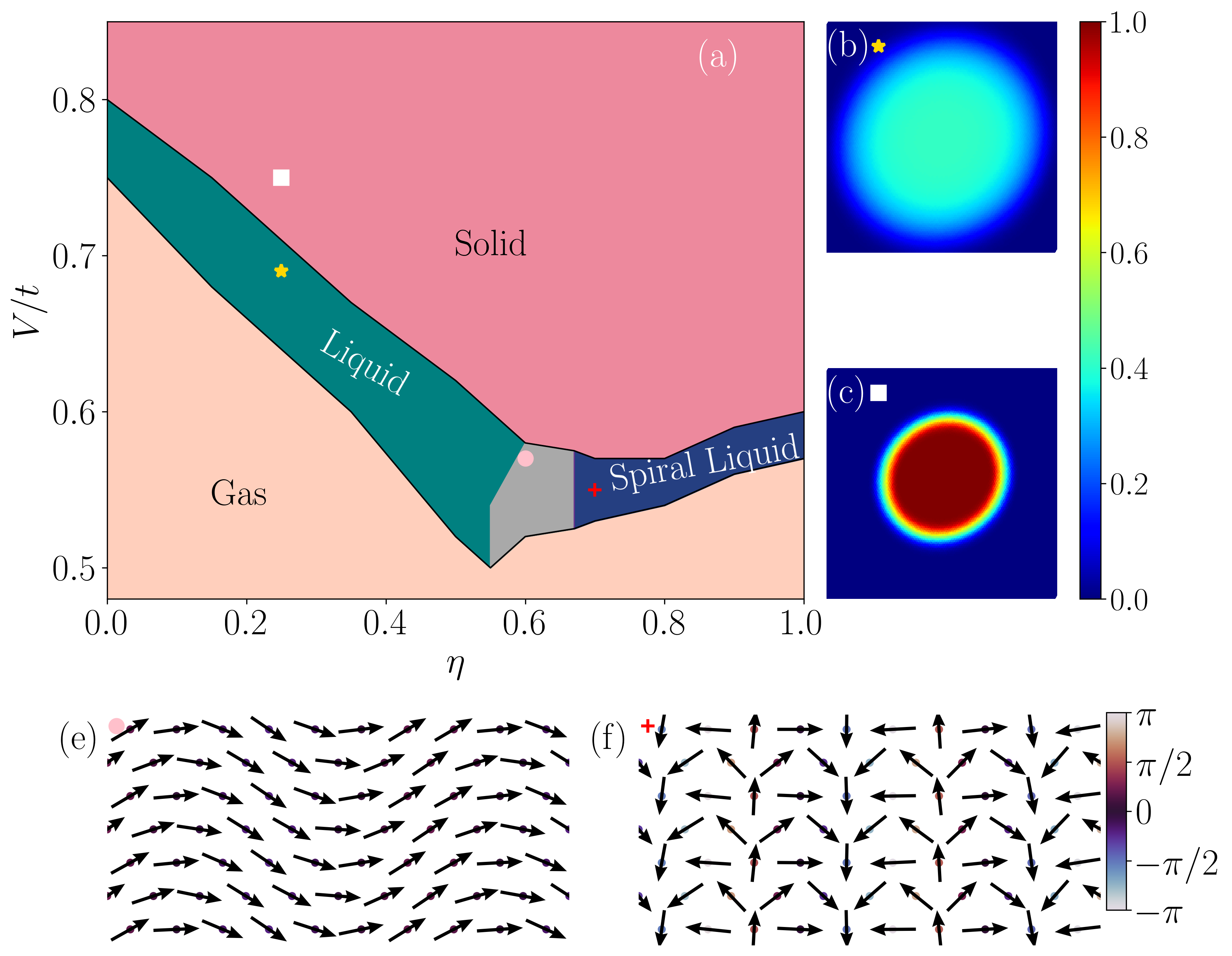}
    \caption{(a) CGMF phase diagram of a $160\times160$ equilateral
    triangular lattice for $N = 2560$ using four-site clusters formed by two adjacent
    triangular plaquettes. (b) Density profile of a self-bound liquid.
    (c) Density profile of a self-bound Mott insulator. In (e) and (f),
    arrows show the local phase of the superfluid order parameter.
    (e) Near the Lifshitz point ($\eta=0.6$), the phase varies slowly
    along $x$ without forming a spiral. (f) In the spiral liquid
    ($\eta\simeq0.7$), the phase winds along $x$ with spatial period
    $2\pi/Q(\eta)\simeq4$.}
    \label{fig:5}
\end{figure}


\paragraph*{Triangular lattice.--}
We now turn to the two-dimensional equilateral triangular lattice
[Fig.~\ref{fig:1} with $h=1$]. Its single-particle dispersion is
$\varepsilon(\mathbf q)/t
=-4\cos(q_x/2)\cos(\sqrt{3}q_y/2)+2\eta\cos q_x$~\cite{Struck2011}. 
The minimum at $\mathbf q=(0,0)$ splits at $\eta=1/2$ into two at
$\mathbf q=(\pm Q,0)$, with $Q=2\arccos[1/(2\eta)]$ for $\eta>1/2$.
At this Lifshitz point, the dispersion is locally quartic along $x$ but
remains quadratic along $y$, i.e. the band flattens in only one direction.

We use cluster Gutzwiller mean-field calculations~\cite{bai_18,luhmann_13,bai_26} for $N=2560$ particles 
in a $160\times160$ lattice with open boundaries, using four-site clusters formed by two adjacent triangular
plaquettes. On the ladder, this method yields
gas--liquid and liquid--solid boundaries in good agreement with DMRG
[Fig.~\ref{fig:2}(a)]. We expect the higher coordination of the triangular
lattice to improve the accuracy of the cluster mean-field approximation.
In two dimensions, partial frustration substantially
lowers the binding threshold but, unlike on the ladder, does not widen
the liquid regime [Fig.~\ref{fig:5}(a)]. Both liquid and solid droplets
have elliptical profiles [Fig.~\ref{fig:5}(b,c)], reflecting the
anisotropic dispersion~\footnote{We attribute the slight skewness of
the density profiles to finite-cluster effects.}.

Below $\eta=1/2$, the phase of the superfluid order parameter
$\langle\hat b_{i_x,i_y}\rangle$ is uniform within the liquid. At large $\eta$, the phase winds along
$x$ with wavelength $2\pi/Q$, forming a self-bound spiral liquid
[Fig.~\ref{fig:5}(f)]. Just
above the Lifshitz point, where the minima are shallow and $Q$ is
small, the phase varies slowly in space without establishing spiral
order [Fig.~\ref{fig:5}(e)].

\paragraph*{Conclusions.--}

Kinetic frustration broadens the self-bound liquid regime of hard-core
dipolar bosons on triangular ladders. At the Lifshitz point, the
two-body binding threshold vanishes and the many-body results are
consistent with liquefaction at arbitrarily weak attraction. The onset
of self-binding is consistent with a continuous transition for
$\eta<1/4$, but exhibits a finite density jump for $\eta>1/4$.
The first-order liquid--solid transition doubles the
droplet density from $1/2$ to $1$ and exhibits hysteresis. The ladder
also hosts self-bound chiral liquids and bond-ordered insulators. On the
two-dimensional triangular lattice, frustration lowers the self-binding
threshold without widening the liquid regime and can stabilize spiral
order within the droplet. Whereas the erbium experiment reached
density waves by suppressing tunneling until dipolar interactions
dominated~\cite{Su2023}, flattening the ladder band minimum offers a
route to self-bound liquids with weak dipoles even at $V\ll t$.

\acknowledgments
We acknowledge the support of the Deutsche Forschungsgemeinschaft (DFG, German Research Foundation) -- Project-ID 274200144 -- SFB 1227 DQ-mat within the project A04, and under Germany's Excellence Strategy -- EXC-2123 Quantum-Frontiers -- 390837967. R.B. acknowledges the support from Ramanujan Fellowship (File No. RJF/2026/000084 ) from the Anusandhan National Research Foundation (ANRF), India.

\paragraph*{Author Contribution --} RB and AD contributed equally to this work.

\paragraph{AI Statement.–} ChatGPT (OpenAI) has been used to improve the writing and check some analytical derivations. Any AI-generated content has been verified by the authors, who take full responsibility for it.

\bibliography{liquefaction_bib}
\setcounter{equation}{0}
\setcounter{figure}{0}
\setcounter{section}{0}
\renewcommand{\theequation}{S\arabic{equation}}
\renewcommand{\thefigure}{S\arabic{figure}}

\clearpage

\onecolumngrid

\section{Two-body binding for \(\eta<1/4\)}
\label{sec:sm:below}

We first discuss the two-body problem for $\eta<1/4$. In the following we employ the same notation as in the main text.  We use $v=V/t$.
For two bosons at sites $i,j$, translational invariance gives
$\Psi_K(i,j)=e^{iK(i+j)/2}\phi_K(j-i)$, where $K$ is the total momentum.
Bosonic exchange implies $\phi_K(-r)=\phi_K(r)$, and the hard-core
constraint imposes $\phi_K(0)=0$. A hop of length $s$ changes the
center-of-mass coordinate by $\pm s/2$. Adding the two ways of
changing the relative separation by $s$ gives a factor
$2\cos(sK/2)$ in the discrete Schr\"odinger equation~\cite{Valiente2008}.
Defining $A_K=-2t\cos(K/2)$ and $B_K=2\eta t\cos K$, we obtain the coupled equations that determine $\phi_K(r)$ and the eigenenergies $E$: 
\begin{align}
(E+V_1-B_K)\,\phi_K(1)
 &= A_K\phi_K(2)+B_K\phi_K(3), \label{eq:sm:contact} \\
(E+V_2)\,\phi_K(2)
 &= A_K[\phi_K(1)+\phi_K(3)]+B_K\phi_K(4),\\
(E+V_r)\,\phi_K(r)
 &= A_K[\phi_K(r-1)+\phi_K(r+1)]+ B_K[\phi_K(r-2)+\phi_K(r+2)],\qquad r\geq3.\label{eq:sm:bulk}
\end{align}
The term $B_K$ on the diagonal at $r=1$ describes next-nearest-neighbor
hops in which one particle passes the other without occupying its site.
Dropping this term would incorrectly treat the hard-core constraint as
forbidding such hops.

For $\eta<1/4$, the band has a single minimum at $q=0$. The binding
channel at the bottom of the two-particle continuum is therefore
$K=0$, with threshold energy $E_{\rm th}=2\varepsilon(0)=(-4+4\eta)t$.
To locate the resonance, we truncate the relative coordinate at
$r=R$, set $\phi_K(R+1)=\phi_K(R+2)=0$, and compute the lowest
eigenvalue $E_2(K;v,R)$ of the resulting banded matrix. We find the
first crossing of $E_2(0;v,R)$ below $E_{\rm th}$ as $v$ increases,
and extrapolate the crossing to $R\to\infty$ using fits in $1/R$.
This identifies the
appearance of a level below the continuum without fitting a scattering
length. For example, for the full dipolar tail at $\eta=0.1$, the
extrapolated threshold is $v_{\rm res}\simeq0.371$. It lies close to
the many-body gas--liquid boundary obtained using DMRG, but does not determine the droplet
density at onset.

At $\eta=1/4$ the relative kinetic energy in the $K=0$ sector is
$2[\varepsilon(q)-\varepsilon(0)]=2t(1-\cos q)^2$. A smooth relative
wave packet supported on separations of order $\ell$ and away from
$r=0$ costs energy of order $t/\ell^4$, whereas the dipolar tail
contributes a negative energy of order $-V/\ell^3$. Thus any $V>0$
binds a pair at the Lifshitz point for the full tail. Although this argument
concerns two-body binding and not the stability of a macroscopic liquid, our DMRG 
calculations are compatible with a gas-liquid transition at vanishing $V/t$.

\section{Two-body binding for \(\eta>1/4\)}

For $\eta>1/4$, the band minima lie at $\pm Q$, where
$Q=\arccos[1/(4\eta)]$. Opposite-minimum pairs have $K=0$, while
same-minimum pairs have $K=\pm2Q$. In both channels the bottom of the
continuum is
\begin{equation}
E_{\rm th}=2\varepsilon(Q)=-t\left(4\eta+\frac{1}{2\eta}\right).
\label{eq:sm:edge}
\end{equation}
More generally, the continuum edge at fixed $K$ is
$\min_q[\varepsilon(K/2+q)+\varepsilon(K/2-q)]$. A pair may lie below
this sector-dependent edge without lying below the energy of two
unbound particles at the band minima. It is the latter comparison,
with Eq.~\eqref{eq:sm:edge}, that determines the lowest-energy
two-particle instability.

We apply the relative-coordinate calculation of the previous section
at $K=0$ and $K=2Q$ (inversion makes $K=-2Q$ equivalent). Let
$v_{\rm opp}$ and $v_{\rm same}$ be the extrapolated crossings of
Eq.~\eqref{eq:sm:edge} in the two sectors. A scan over total momenta
in the parameter range studied finds the first crossing in one of
these sectors, so the two-particle threshold is
$v_{\rm 2B}=\min(v_{\rm opp},v_{\rm same})$. For the equilateral
ladder, the opposite-minimum channel binds first below the crossing
at $\eta_\times\simeq0.558$, and the same-minimum channel binds
first above it. The exchange of leading channels accounts for
the kink in $v_{\rm 2B}(\eta)$. The two same-minimum choices remain
degenerate in the two-body problem; their lower threshold is consistent
with, but does not by itself imply, spontaneous chirality in the
many-body liquid. Nor does either threshold determine the size of the
gas--liquid density jump. 
Our DMRG calculations show that the evaluated $v_{2B}(\eta)$ matches very well with the gas-liquid transition. Moreover, we observe the transition into a chiral liquid for $\eta\gtrsim 0.6$, as expected from the instability against pairs at the same minimum.

\section{Jordan--Wigner estimate of the droplet density}

We introduce the Jordan-Wigner transformation $\hat b_j=e^{i\pi\sum_{\ell<j}\hat n_\ell}\hat c_j$,
where $\hat c_j$ is a spinless fermion and
$\hat n_j=\hat c_j^\dagger\hat c_j$. The string cancels for nearest
neighbors, but a next-nearest-neighbor hop retains the parity of the
intermediate site. Thus the exact fermionic Hamiltonian in the bulk is
\begin{align}
\hat H={}&-t\sum_j(\hat c_j^\dagger\hat c_{j+1}+\mathrm{H.c.})
+\eta t\sum_j
 [\hat c_j^\dagger(1-2\hat n_{j+1})\hat c_{j+2}+\mathrm{H.c.}]
 -\sum_{j,r>0}V_r\hat n_j\hat n_{j+r}.
\label{eq:sm:jw}
\end{align}
We evaluate this Hamiltonian in the Slater determinant obtained by
filling the lowest states of the bare band at filling $n$, following
the variational strategy of Ref.~\cite{Morera2023}. For this
inversion-symmetric state, the correlators
$C_r=\langle\hat c_j^\dagger\hat c_{j+r}\rangle$ are real. Wick's
theorem gives
$\langle\hat c_j^\dagger\hat n_{j+1}\hat c_{j+2}\rangle
=nC_2-C_1^2$ and
$\langle\hat n_j\hat n_{j+r}\rangle=n^2-C_r^2$ for $r>0$. Hence
the energy per particle is
\begin{align}
e(n)={}&\frac{-2tC_1+2\eta t[(1-2n)C_2+2C_1^2]}{n}
-\frac{1}{n}\sum_{r>0}V_r(n^2-C_r^2).
\label{eq:sm:energy}
\end{align}
We minimize $e(n)$ over $0<n\leq1$ and compare it with the dilute
gas value $e(0^+)=\varepsilon_{\min}$. The first minimum below the
gas value indicates self-binding within the ansatz; its location is
the predicted bulk filling. \\

\subsection{Gas--liquid density jump}
For $\eta>1/4$ and sufficiently low $n$, the occupied intervals are
$[-k_2,-k_1]\cup[k_1,k_2]$. Particle counting gives
$k_2-k_1=\pi n$, and imposing $\varepsilon(k_1)=\varepsilon(k_2)$ yields
\begin{equation}
k_1=-\frac{\pi n}{2}
+\arccos\!\left[\frac{\cos Q}{\cos(\pi n/2)}\right].
\label{eq:sm:k1}
\end{equation}
The two intervals meet at $k_1=0$, where the Fermi energy reaches the
local maximum at $q=0$. Using $\varepsilon(\pi n_c)=\varepsilon(0)$
gives the merger density
\begin{equation}
n_c=\frac{1}{\pi}\arccos\!\left(\frac{1}{2\eta}-1\right).
\label{eq:sm:nc}
\end{equation}
Above $n_c$, the occupied interval is $[-\pi n,\pi n]$. Integrating
over the occupied momenta gives
\begin{equation}
C_r=
\begin{cases}
[\sin(rk_2)-\sin(rk_1)]/(\pi r), & n<n_c,\\
\sin(\pi rn)/(\pi r), & n\geq n_c.
\end{cases}
\end{equation}
The latter expression also applies on
the single-minimum side of the Lifshitz point.

The correlators are continuous at $n_c$ but change slope. Indeed, the
equal-energy condition implies $k_2'(n_c^-)=0$ and
$k_1'(n_c^-)=-\pi$, so that $C_r'(n_c^-)=1$, whereas
$C_r'(n_c^+)=\cos(\pi rn_c)$. The variational energy can therefore
have a cusp minimum when its left slope is negative and its right
slope is positive. When this minimum first
becomes degenerate with the gas and is favored over the solid, the
ansatz gives $n_{\rm GL}=n_c$. This accounts for the estimate used
on the two-minimum side for $1/4<\eta<1/2$, where $n_c<1/2$.
The merger alone does not guarantee pinning, and the Jordan--Wigner
string precludes identifying the fermionic occupations with the
bosonic momentum distribution. \\

\subsection{Liquid--solid transition and bistability}
At full filling the hopping energy vanishes and
$e(1)=-S$, where $S=\sum_{r>0}V_r$. The liquid and solid coexist
when an interior liquid minimum $n_\ell$ satisfies $e(n_\ell)=e(1)$.
To see why half filling is special, we write the homogeneous bulk energy
density as $\mathcal E(n)=ne(n)$. Under the exact bosonic
particle--hole transformation, the hopping is unchanged and the
interaction changes by $2S\hat N-LS$. It follows that
\begin{equation}
\mathcal E(1-n)=\mathcal E(n)+S(2n-1),\qquad
G(1-n)=G(n),\quad G(n)=\mathcal E(n)+Sn .
\label{eq:sm:ph}
\end{equation}
Here $G(n)$ is measured relative to the line joining the vacuum and
solid. At coexistence, $G(n_\ell)=0$ at the liquid minimum. If the
homogeneous liquid minimum is unique, the symmetry fixes it at
$n_\ell=1/2$. 

Bistability in the variational energy means that both minima persist
over an interval of $v$: the liquid is an interior minimum, and the
solid is a one-sided minimum at $n=1$. Their energies cross at the
equilibrium transition, but either minimum can persist on the side
where it is metastable. For example, at $\eta=0.3$ and $v=0.75$,
Eq.~\eqref{eq:sm:energy} gives a lower-energy solid and a local
liquid minimum near $n=1/2$, as in the inset of the hysteresis figure
in the main text. The two minima explain why sweep history can affect
the observed filling; the static ansatz does not predict the width of
the dynamical hysteresis loop.

\end{document}